\documentclass[11pt,a4paper]{article}
\usepackage[margin=28mm,headheight=14pt]{geometry}
\usepackage[T1]{fontenc}
\usepackage{lmodern}
\usepackage{amsmath,amssymb,amsthm,booktabs,graphicx,xcolor,microtype}
\usepackage[round,authoryear]{natbib}
\usepackage{hyperref}
\definecolor{deep}{RGB}{20,72,89}
\hypersetup{colorlinks=true,linkcolor=deep,citecolor=deep,urlcolor=deep,pdftitle={Nonparametric Abundance Estimation from Replicated First-Detection Times}}
\newtheorem{thm}{Theorem}
\newtheorem{prop}[thm]{Proposition}
\newtheorem{cor}[thm]{Corollary}
\newtheorem{lem}[thm]{Lemma}
\newcommand{\E}{\mathbb E}
\newcommand{\Prb}{\mathbb P}

\newcommand{\var}{\operatorname{var}}
\newcommand{\cov}{\operatorname{cov}}
\newcommand{\diag}{\operatorname{diag}}
\newcommand{\ind}{\mathbf 1}
\newcommand{\norm}[1]{\left\|#1\right\|}
\newcommand{\op}{o_{\Prb}}
\newcommand{\Op}{O_{\Prb}}
\newcommand{\G}{\mathcal G}
\newcommand{\I}{\mathcal I}
\newcommand{\B}{\mathcal H}
\newcommand{\A}{\mathcal A}
\newcommand{\dd}{\,\mathrm d}
\newcommand{\st}{\ast}
\newcommand{\tr}{^{\mathsf T}}
\newcommand{\dth}{\partial_\theta}
\newcommand{\doi}[1]{\href{https://doi.org/#1}{\nolinkurl{doi:#1}}}

\allowdisplaybreaks[2]
\begin{document}
\title{\bfseries\color{deep} Nonparametric Abundance Estimation from\\[4pt]Replicated First-Detection Times}
\author{Huynh Huu Dinh\thanks{Corresponding author. E-mail: \href{mailto:huynhhuudinh@iuh.edu.vn}{huynhhuudinh@iuh.edu.vn}.\newline ORCID: \url{https://orcid.org/0000-0001-9762-0203}.}\\[6pt]
\small Faculty of Fundamental Science, Industrial University of Ho Chi Minh City\\
\small 12 Nguyen Van Bao Street, Hanh Thong Ward, Ho Chi Minh City, Vietnam}
\date{}
\maketitle
\thispagestyle{plain}
\begin{abstract}
How much precision does a survey gain by recording when a species is first detected on each visit? For closed Poisson populations, paired detection indicators already identify mean abundance even when individual detection distributions vary freely across visits. We quantify the additional information in the timing records. A projection of the grouped likelihood score gives an efficient one-step estimator for any fixed table. As recording intervals shrink, the grouped information approaches the semiparametric bound for exact times. A cross-fitted estimator attains this bound under conditions on marginal bin probabilities. We derive the leading information loss and use it to allocate recording intervals across and within visits. Timing adds little information at first order when detection is rare. In a high-detection example, four score-based intervals per visit retain 97\% of the information on a fine grid, compared with 76\% for binary records. Under misspecification the paired and grouped targets can differ. We derive a finite-exposure criterion for the sign of pairwise bias and give two reversals that dispersion alone cannot predict. In paired surveys of eight bird species at 385 Pennsylvania points, a common-shape Weibull model predicted slightly better for seven species. Simulations with strongly differing visit shapes show where flexible margins can improve interval coverage.
\end{abstract}


\section{Introduction}
A field team can record whether it encountered a species, the minute of its first encounter, or the exact waiting time. These protocols have the same number of visits and the same observation window. Their value for estimating abundance depends on how much the timing of one encounter says about the timing of another at the same site. If most sites yield an encounter on every visit, two binary records have little variation. If encounters are rare, the limiting resource may instead be the number of sites detected twice.

The abundance-induced association underlying repeated presence records goes back to \citet{rn}. Replicated counts provide a related source of information \citep{royle,barker}. Time-of-detection studies use within-visit information in several forms \citep{alldredge,martinschwarze}. For first encounters, \citet{strebel} developed a model with exponential individual waiting times. Exact likelihoods and a common framework for occurrence and abundance clarify how the waiting-time law enters the analysis \citep{haines,priya}. A practical difficulty is that observers, weather and vocal activity may produce markedly different timing profiles on repeated visits.

In a companion study, \citet{boundary} examines when a likelihood estimate of abundance is finite. We use its one-visit identified set and two-visit inversion as starting points. Here the detection distributions are unrestricted on their observed windows. Our question is how much information about abundance survives after estimation of these distributions. We characterize the full set of observable restrictions and show how to turn the restrictions into efficient weights. The paper also separates the population targets of different estimators when the working law fails.

The dependence parameter has a natural interpretation as inverse Poisson abundance. Related methods include shared-frailty cure models \citep{diao} and semiparametric copula estimation \citep{segers}. For censored bivariate survival data, \citet{cheng} derived an efficiency bound and constructed an efficient estimator by approximating log baseline hazards with splines. In the present experiment each visit has a terminal atom and its finite marginal probability has a parameter-dependent upper bound. We work directly with the observable probability table for any fixed number of visits. This gives a sequence of computable bounds indexed by recording resolution and an estimator based on sample splitting \citep{bkrw,ddml}.

Three results connect inference and design. First, the cost of projecting the grouped version of the efficient score off the grouped nuisance space is fourth order in the mesh. Second, cross-fitting attains the exact-time bound even if many joint cells are empty. Third, the leading loss is a sum of visit-specific contributions. The familiar cube-root density from scalar quantization \citep{farias} now uses derivatives of a single efficient score across correlated visits and censored observations. The resulting choice of intervals complements the choice of sites, duration and number of visits \citep{design}.

Sections~\ref{sec:id}--\ref{sec:test} develop identification, estimation and diagnostics. Sections~\ref{sec:eff} and~\ref{sec:design} give the efficiency and design results. Section~\ref{sec:target} studies misspecification. Simulations and a reanalysis of paired forest-bird surveys then compare accuracy, predictive fit and sensitivity to the abundance law.

\section{Observation law and identification}\label{sec:id}
Consider $n$ independent sites with identically distributed abundances $N_i\sim\mathrm{Poisson}(\lambda)$, $0<\lambda<\infty$. The same individuals remain at site $i$ over a fixed number $J$ of visits. Given $N_i$, all individual waiting times are independent across individuals and visits. Visit $j$ has individual distribution function $F_j$ common across sites, with $F_j(0)=0$. An individual may remain undetected throughout the observation window. Write $T_{ij}$ for the minimum waiting time, with the empty minimum equal to infinity. The record $Y_{ij}$ equals $T_{ij}$ if $T_{ij}\le\tau_j$ and the symbol $\st$ otherwise. Order $\st$ after all finite times. Grouping replaces a finite time by its interval index. We assume deterministic deadlines, retain sites with no detections and suppress the site index when possible.

For nonempty $A\subseteq\{1,\ldots,J\}$ and $0\le t_j\le\tau_j$, define
\[
 S_A(t_A)=\Prb(Y_j>t_j,\ j\in A),\quad H_A=-\log S_A,\quad
 H_j=H_{\{j\}},\quad \theta=1/\lambda .
\]
Write $G_j=1-S_j$ for the site detection distribution on the observed window. Conditional survival is $\{\prod_{j\in A}(1-F_j(t_j))\}^{N}$. Averaging over $N$ yields
\begin{equation}\label{law}
 H_j(t)=\lambda F_j(t),\qquad
 H_A(t_A)=L_A(\theta,H):=
 \frac{1-\prod_{j\in A}(1-\theta H_j(t_j))}{\theta}.
\end{equation}
This identity follows directly from the Poisson generating function. All survivals are bounded below by $\exp(-\lambda)$. The inversion and single-visit set below are also given by \citet{boundary}. We include the argument to establish sufficiency of the observable conditions, allowing jumps and visit-specific deadlines. We work on the stated record space with no mass at time zero.

\begin{thm}[Identification and observable restrictions]\label{id}
Suppose at least two visits have positive detection probability by their deadlines.
For any distinct visits $j,k$ and thresholds with $H_j(s)H_k(t)>0$,
\begin{equation}\label{inverse}
 \theta=\frac{H_j(s)+H_k(t)-H_{jk}(s,t)}{H_j(s)H_k(t)},\qquad
 \lambda=\frac{H_j(s)H_k(t)}{\log\{S_{jk}(s,t)/(S_j(s)S_k(t))\}},
 \qquad F_l=\theta H_l.
\end{equation}
The observed law identifies each $F_l$ on its observation window, or at its recorded cutpoints under grouping. Conversely, an observed law with positive joint survival at the deadlines belongs to this model if and only if a common $\theta>0$ satisfies $\theta H_j(\tau_j)\le1$ for all $j$ and \eqref{law} for every $|A|\ge2$ and every available threshold vector.
\end{thm}
If instead only one visit $j$ is informative, the identified set for $\lambda$ is $[H_j(\tau_j),\infty)$.
\begin{proof}
The pair expansion of \eqref{law} gives \eqref{inverse}. Conversely $\theta H_j$ is nondecreasing, right-continuous and bounded by one. Extend it to a distribution beyond the deadline, interpolating monotonically between cutpoints when needed. Independent individual times with these distributions and a Poisson count of mean $1/\theta$ reproduce every specified survival probability. Upper rectangles and their marginal versions determine the joint law. For the remark after the theorem, the same construction works for every stated $\lambda$ with one informative visit, and smaller means would require a probability above one.
\end{proof}

The nonparametric component is the visit-specific detection law. It cannot be extended to an arbitrary abundance distribution without a normalization. For example, replacing $N$ by $bN$ and $1-F_j$ by $(1-F_j)^{1/b}$ for an integer $b>1$ preserves every conditional survival after relabelling the latent count. It multiplies mean abundance by $b$. Even within the Poisson family the data cannot establish independence of individual detection opportunities. Mark each individual permanently observable with probability $q$, independently across individuals. An unmarked individual is never seen. Thinning gives exactly the observation law of a population of mean $q\lambda$. A test using the recorded times alone cannot detect this distinction.

\paragraph{What the pair formula estimates.}
For a general two-visit law, assume the deadline survivals are positive, both margins are informative and $H_1+H_2-H_{12}>0$. Define
\[
 \lambda_{\rm pair}=\frac{H_1H_2}{H_1+H_2-H_{12}}.
\]
This is the probability limit of the reciprocal of \eqref{raw}. Section~\ref{sec:target} derives the corresponding limit for the grouped update.

\begin{prop}[Pair targets under departures]\label{depart}
At the two deadlines the following statements hold.
\begin{enumerate}
\item[(a)] Let $N$ be Poisson with mean $\lambda$. Give each individual an independent copy of a probability pair $(P_1,P_2)$, independent of $N$, with $\E(P_1P_2)>0$. Given these pairs let detections be independent. Then
$\lambda_{\rm pair}=\lambda(\E P_1)(\E P_2)/\E(P_1P_2)$.
\item[(b)] Let the shared number of individuals be Poisson with mean $\lambda\psi$, $0<\psi\le1$, and add independent Poisson numbers of mean $\lambda(1-\psi)$ at each visit, independently of the shared count. With the original detection mechanism, $\lambda_{\rm pair}=\lambda/\psi$. The full two-visit record law coincides with the closed model with mean $\lambda/\psi$ and curves $\psi F_j$.
\item[(c)] Let the closed count have generating function $\varphi$, mean $\mu>0$, variance $\sigma^2>0$ and finite third moment. Under independent individual detections with common probabilities within visits,
\[
 H_j=-\log\varphi(1-F_j),\qquad
 H_{12}=-\log\varphi((1-F_1)(1-F_2)).
\]
As $F_1,F_2\downarrow0$ with fixed positive ratio, $\lambda_{\rm pair}\to\mu^2/\sigma^2$.
\end{enumerate}
\end{prop}
\begin{proof}
Poisson marking gives $H_j=\lambda\E P_j$ and $H_1+H_2-H_{12}=\lambda\E(P_1P_2)$ in (a). In (b) only shared individuals contribute to the interaction, which equals $\lambda\psi F_1F_2$ at every pair of thresholds. Substitution in \eqref{law} reproduces both margins and this interaction. This calculation also explains the sensitivity of the inversion in \citet{boundary} to incomplete closure. For (c), set $s_j=-\log(1-F_j)$ and $s=s_1+s_2$. The one-sided expansion $\log\varphi(e^{-v})=-\mu v+\sigma^2v^2/2+O(v^3)$ gives $H_1+H_2-H_{12}=\sigma^2s_1s_2+O(s^3)$ and $H_1H_2=\mu^2s_1s_2+O(s^3)$. The fixed ratio controls the remainder after division.
\end{proof}

Positive covariance in (a) lowers the pair target and negative covariance raises it. The equivalence in (b) is specific to two visits and the stated sharing mechanism. In (c), a constant positive count would instead give zero interaction. At fixed detection probabilities, higher moments can reverse the direction suggested by the weak-detection limit (Corollary~\ref{tilt} and the examples that follow it).

\paragraph{Higher-order information.}
For three visits the restriction is
\[
 H_{123}=H_1+H_2+H_3-\theta(H_1H_2+H_1H_3+H_2H_3)
             +\theta^2 H_1H_2H_3 .
\]
In an interior binary table add $\epsilon(-1)^{x_1+x_2+x_3}$ to cell $(x_1,x_2,x_3)\in\{0,1\}^3$, with $0<|\epsilon|$ smaller than the smallest cell probability. All pairs are unchanged but the triple survival changes. Theorem~\ref{id} rules out a second parameter value that could explain the new law. This construction also applies to a two-category subtable of a larger three-visit table.

\section{An explicit estimator and its sampling law}\label{sec:func}
Set $Z_A(t_A)=\prod_{j\in A}\ind\{Y_j>t_j\}$ and use the sample proportions $\widehat S_A=\Prb_n Z_A$, where $\Prb_n$ averages over sites. Write $\widehat H_A=-\log\widehat S_A$. Choose a fixed, informative anchor pair of thresholds. A raw estimator $\widetilde\theta$ is obtained by substitution in \eqref{inverse}. The empirical version of the inversion in \citet{boundary} needs only three counts. With $n_j,n_k$ the numbers of sites without a detection by the respective thresholds and $n_{jk}$ the number without either detection,
\begin{equation}\label{raw}
 \widetilde\theta=\frac{\log\{n n_{jk}/(n_j n_k)\}}
 {\log(n/n_j)\log(n/n_k)} .
\end{equation}
For instance, if $n=1000$ and $(n_j,n_k,n_{jk})=(400,500,250)$, the estimated mean is $\log(2.5)\log(2)/\log(1.25)=2.85$ to two decimals. Changing only $n_{jk}$ to 200 makes the estimated inverse mean zero. This illustrative table shows why marginal detection counts cannot be substituted for pairs.

For $a=(j,k,s,t)$ set $x=H_j(s)$, $y=H_k(t)$ and define the centered functions
\begin{equation}\label{infl}
 B_A=1-Z_A/S_A,\qquad
 \psi_a=\frac{(1-\theta y)B_j+(1-\theta x)B_k-B_{jk}}{xy}.
\end{equation}
The arguments of $B$ are those in $a$. Let $\mathcal D$ be a fixed collection of such indices with $\inf_{\mathcal D}xy>0$. For a signed measure $\nu$ of finite total variation and mass one on $\mathcal D$, set $\widehat\theta_\nu=\int\widetilde\theta_a\dd\nu(a)$, $\psi_\nu=\int\psi_a\dd\nu(a)$, $\widehat\lambda_\nu=1/\widehat\theta_\nu$ and $\widehat F_l=\widehat\theta_\nu\widehat H_l$.

\begin{thm}[Functional limit]\label{clt}
Uniformly on $\mathcal D$, $\sqrt n(\widetilde\theta_a-\theta)=n^{-1/2}\sum_i\psi_a(Y_i)+\op(1)$. For $\widehat\theta_\nu,\widehat\lambda_\nu$ and the entire collection of $\widehat F_l$, the joint root-$n$ limit is centered Gaussian, with covariance given by the following influence functions in that order.
\[
 \psi_\nu,\qquad -\lambda^2\psi_\nu,\qquad
 H_l(t)\psi_\nu+\theta B_l(t).
\]
In particular $\cov(B_A(s),B_D(t))=S_{A\cup D}(s\vee t)/\{S_A(s)S_D(t)\}-1$, where shared coordinates take the larger threshold. The expansion concerns the unprojected plug-in curves. At a boundary, clipping the curves to $[0,1]$ may change their limit. For finitely many anchors the conclusion holds with estimated weights summing to one and converging in probability to fixed weights.
\end{thm}
\begin{proof}
The finite union of classes of upper rectangles is a bounded Vapnik--Chervonenkis class and hence Donsker \citep{vw}. Uniform consistency and the lower survival bound allow a uniform Taylor expansion of the negative logarithm with quadratic remainder. Differentiation of \eqref{inverse} gives \eqref{infl}. Integration, reciprocation at $\theta>0$ and multiplication by the marginal log survivals are differentiable operations on these domains. The covariance follows by intersecting rectangles. For random weights the difference acts on a tight vector of centered, scaled errors since both weight vectors have mass one.
\end{proof}

When $\Omega=(\E\psi_a\psi_b)_{a,b}$ is positive definite, the variance-minimizing pair weights are $\Omega^{-1}\ind/(\ind\tr\Omega^{-1}\ind)$, by constrained least squares. Site-level plug-in covariances suffice. The next section gives a weighting method that also uses higher-order restrictions.

\paragraph{Weak samples.}
A zero count can invalidate a logarithm. A nonpositive $\widetilde\theta$ cannot yield a positive finite abundance estimate. We keep such outcomes visible. An interval $[l,u]$ on the inverse scale with $l\le0<u$ gives an unbounded upper endpoint for $\lambda$, namely $[1/u,\infty)$. If $u\le0$, the interval contains no admissible value. Fixed-interior asymptotics give no uniform coverage guarantee as detection vanishes. We stabilize the pilot before evaluating the grouped score. A positive updated inverse must also satisfy the endpoint inequalities before it can define a fitted probability law. The final one-step estimate remains unconstrained.

\section{Efficient weighting for grouped histories}\label{sec:grid}
Visit $j$ has $K_j$ detection intervals, the last ending at $\tau_j$, and one nondetection category. Let $\G$ denote this product grid, $M=\prod_j(K_j+1)$ and $d=\sum_j K_j$. Use the $d$ positive marginal log survivals $h=(H_j(t_{jr}))_{j,r}$ as nuisance parameters. Throughout the efficiency analysis we assume the following interior conditions: every finite interval has positive individual detection mass, $\theta H_j(\tau_j)<1$ for every visit, and at least two visits are informative. Let $\eta=(\theta,h)$, $p=p(\eta)$ be the $M$-vector of cell probabilities, $D=(D_\theta,D_h)=\partial p/\partial\eta\tr$, and $V=\diag(p)$. To compute $p$, evaluate $\exp(-L)$ on the product of cutpoints including zero. Take successive lower-end minus upper-end differences in each dimension, retaining the last survival as the star category. Every cell has positive probability by the contribution of $N=1$.

Let $Q$ have orthonormal columns spanning $V^{-1/2}D_h$. Define
\begin{equation}\label{project}
 z=(I-QQ\tr)V^{-1/2}D_\theta,\qquad
 \I_\G=z\tr z,\qquad w_\G=V^{-1/2}z/\I_\G.
\end{equation}
The vector $w_\G$ is a function of the observed cell. For a root-$n$ consistent interior pilot $\widetilde\eta$ and empirical cell proportions $f$, set
\begin{equation}\label{one}
 \widehat\theta_\G=\widetilde\theta+
 w_\G(\widetilde\eta)\tr\{f-p(\widetilde\eta)\}.
\end{equation}
In the absence of an admissible raw estimate, the smoothed and clipped pilot in Appendix~\ref{app} is used. Only one projection is needed. This avoids optimizing a likelihood near the infinite-abundance boundary.

\begin{thm}[Grouped efficiency]\label{group}
On a fixed grid satisfying the stated interior conditions with at least two informative visits, $\I_\G>0$ and
\[
 \sqrt n(\widehat\theta_\G-\theta)=
 n^{-1/2}\sum_i w_\G(Y_i)+\op(1)
 \ \Longrightarrow\ N(0,\I_\G^{-1}).
\]
This is the information bound with unknown grouped margins. Optimal covariance weighting of all empirical restrictions $\widehat H_A-L_A(\theta,\widehat h)$, $|A|\ge2$, gives the same first-order estimator. For $J=2$ the optimally weighted pair estimates use all these restrictions.
\end{thm}
\begin{proof}[Proof outline]
The margins and one informative pair give a differentiable left inverse for $(\theta,h)$, so $D$ has full column rank. The standardized nuisance projection yields
$p\tr w_\G=0$, $D_\theta\tr w_\G=1$ and $D_h\tr w_\G=0$. These identities cancel the pilot error to first order. Among centered functions with the two derivative constraints, Cauchy--Schwarz against $z$ gives variance at least $1/\I_\G$, attained by $w_\G$.

In marginal and joint log-survival coordinates the restrictions have identity derivative in the joint coordinates. Their $M-1-d$ centered gradients span the space orthogonal to the nuisance scores. Optimal covariance weighting thus minimizes variance over the same set of influence functions \citep{hansen}. For two visits every restriction is a scaled pair contrast. Section~S2 gives the details.
\end{proof}

The first-order sampling variance for $\widehat\lambda_\G$ is $\lambda^4/(n\I_\G)$. The detection-curve limit in Theorem~\ref{clt} applies with $\psi_\nu$ replaced by $w_\G$ if marginal empirical curves are retained. Inverting the information for $\theta$ alone while holding the margins known would in general overstate precision.

\paragraph{A strict gain from the third visit.}
Take three binary visits with $\lambda=8\log 2$ and $F_j(\tau_j)=1/2$. Write $x=4\log 2$. The single, pair and triple nondetection probabilities are $1/16$, $1/64$ and $1/128$. Let $U=x^2\sum_{j<k}\psi_{jk}/3$ and set
\[
 V_3=\tfrac14\sum_j B_j-B_{123}-2U .
\]
By exchangeability and convexity, equal weighting minimizes variance among pair combinations. The variable $V_3$ is the first-order residual $L_{123}(\widehat\theta,\widehat H)-\widehat H_{123}$ when the pair average estimates $\theta$, because $\dth L_{123}=-2x^2$. It has zero derivative along every model path. The covariance formula of Theorem~\ref{clt} gives
\[
 \var(U)=24,\qquad \var(V_3)=455/16,\qquad \cov(U,V_3)=-4.
\]
Removing the linear projection on $V_3$ reduces variance from $24/x^4$ to $(24-256/455)/x^4$. This is the full grouped bound. An efficient influence function can be symmetrized, and centered symmetric functions of the number of nondetections form a three-dimensional space. Unit derivative in $\theta$ and zero derivative for a common marginal change impose two independent constraints by \eqref{inverse}. Symmetry gives the remaining individual marginal constraints. The sole remaining direction is spanned by $V_3$. Thus pairs can lose information even under a correct model.

\section{Specification tests}\label{sec:test}
The fitted association must be constant across pairs and thresholds and must obey the higher-order identities. We give a finite-table diagnostic and a test for the entire observed law.

\subsection{A fixed table}
Let $P_D$ project onto the columns of $V^{-1/2}D$. Evaluate the following statistic at the same interior pilot as in \eqref{one}.
\begin{equation}\label{test}
 X^2_\G=n\norm{(I-P_D)V^{-1/2}(f-p)}^2 .
\end{equation}
\begin{prop}[Calibration and local power]\label{cal}
If $r=M-d-2>0$, then $X^2_\G\Rightarrow\chi^2_r$ under the model. Under cell probabilities $p+n^{-1/2}v$ with $\ind\tr v=0$, the limiting law is noncentral chi-square with $r$ degrees of freedom and noncentrality $\norm{(I-P_D)V^{-1/2}v}^2$ at the null parameter.
\end{prop}
\begin{proof}
The projection removes the first-order expansion of $p(\widetilde\eta)-p$. The standardized multinomial limit has covariance $I-\sqrt p\sqrt p\tr$ and mean $V^{-1/2}v$, with square root taken componentwise. All $d+1$ columns are orthogonal to $\sqrt p$. Removing them leaves an identity covariance on an $r$-dimensional space. The local alternatives are contiguous by positivity of the finite cell probabilities, so the pilot remains root-$n$ consistent.
\end{proof}

Two binary visits yield $r=0$. One extra cutpoint on just one of them gives $r=1$. Three binary visits give $r=3$. A local version of the alternating perturbation in Section~\ref{sec:id} has strictly positive noncentrality, since zero marginal and pair derivatives force the parameter derivative to vanish. Test \eqref{test} is a local projection at a pilot. A fixed departure tangent to the projection at the pilot limit may escape detection. The next test uses the equality restrictions directly.

\subsection{All observation times}
Fix a pair of informative deadlines to estimate $\widetilde\theta$ by \eqref{raw}. Define
\[
 \widehat R_A(t_A)=\widehat H_A(t_A)-
 L_A(\widetilde\theta,\widehat H),\qquad
 U_n=\sqrt n\max_{|A|\ge2}\sup_{t_A}|\widehat R_A(t_A)|.
\]
Use all original cutpoints for grouped data and all observed event times plus zero and the deadlines for continuous data. Step functions make these finite computations exact. The inferential question is whether the observed equalities hold. We report a nonpositive anchor or a fitted endpoint at or above one as an admissibility warning. Neither warning automatically rejects the equalities. If any required log or anchor denominator is undefined, report the test as unavailable and count the case as a nonrejection in unconditional simulation rates. In particular, failure to separate the anchor from zero signals weak information about a finite abundance.

\begin{prop}[Simultaneous test of the equalities]\label{omni}
At a fixed interior null the processes $\sqrt n\widehat R_A$ converge jointly to centered Gaussian processes with covariance induced by
\begin{equation}\label{resid}
 \xi_A=B_A-\sum_{j\in A}\left\{\prod_{k\in A\setminus\{j\}}
 (1-\theta H_k)\right\} B_j-(\dth L_A)\psi_{\rm anchor}.
\end{equation}
For independent standard normal multipliers $g_i$, use the conditional $(1-\alpha)$ quantile of the same supremum applied to
$n^{-1/2}\sum_i g_i(\widehat\xi_{A,i}-\overline{\widehat\xi}_A)$.
The resulting test has asymptotic level $\alpha$ if the limiting supremum distribution is continuous and strictly increasing at its critical quantile. It is consistent against fixed alternatives with positive joint survival at the deadlines, informative anchor margins and at least one nonzero population residual evaluated at the limiting anchor.
\end{prop}
\begin{proof}
Extend $L_A$ polynomially to all real $\theta$. In particular, $L_A(0,H)=\sum_{j\in A}H_j$. The chain rule and Theorem~\ref{clt} give \eqref{resid}. The bounded rectangle classes satisfy the conditional multiplier central limit theorem \citep{vw}. Positive survival and informative anchor margins give uniform convergence of the coefficients in the finite sums of rectangle indicators, which permits plug-in centering and scaling. Continuity at the quantile gives the null claim. Under a stated alternative the limiting residual is bounded away from zero at some threshold, whereas the conditional critical value remains bounded in probability. This proves consistency.
\end{proof}

At independence the polynomial equalities hold at $\theta=0$. The test therefore cannot certify that abundance is finite. Two binary visits have no residual degrees of freedom. A rule that rejects solely because $\widetilde\theta\le n^{-1/4}$ would reject even estimates close to the truth whenever $n<\lambda^4$. We quantify this effect in Section~\ref{sec:num}. For a stable evaluation, start at $L=L'=0$ and append one marginal hazard $h$ at a time by updating $(L,L')$ to $((1-\theta h)L+h,(1-\theta h)L'-hL)$ using the old values on the right.

\section{Exact times and the semiparametric bound}\label{sec:eff}
We now assume each $G_j$ is absolutely continuous with positive density almost everywhere on its window. Write $a_j=G_j(\tau_j)\in(0,1)$ and assume $\theta[-\log(1-a_j)]<1$ for every visit. All results are pointwise at these interior distributions with fixed $J$. The probability coordinate
\[
 U_j=G_j(Y_j)\ \text{for a detection},\qquad U_j=\st\ \text{otherwise}
\]
has law $Q_j=\mathrm{Leb}|_{[0,a_j]}+(1-a_j)\delta_\st$. These coordinates describe the true experiment for analysis. The estimator uses the clock times through a deterministic grid. The probability coordinates simplify the proof without requiring the analyst to know $G_j$.

\subsection{Scores with a censoring atom}
For $u=(u_1,\ldots,u_J)$ put $x_j=-\log(1-u_j)$ for finite coordinates and use $u_j=a_j$ in this formula at a star. Define
\[
 C_\theta(u)=\exp\left\{\frac{\prod_j(1-\theta x_j)-1}{\theta}\right\}.
\]
On a stratum with finite coordinates $D_0$ and stars $D_0^c$, the joint density relative to $\prod_j Q_j$ is
\begin{equation}\label{dens}
 c_\theta(u)=
 \frac{(-1)^{|D_0|}\partial_{u_{D_0}}C_\theta(u)}
 {\prod_{j\notin D_0}(1-a_j)}.
\end{equation}
Here the mixed derivative differentiates each finite coordinate once. In particular, for two detections with $x=-\log(1-u)$, $y=-\log(1-v)$, the density is
\[
 e^{\theta xy}\{(1-\theta x)(1-\theta y)+\theta\}.
\]
On every closed stratum $c_\theta$ is smooth and bounded above and away from zero locally in the interior parameters. For the lower bound, retain the $N=1$ component, using $\dd F_j/\dd G_j=\theta/(1-u_j)$ and $1-F_j(\tau_j)>0$. Write $P$ for the joint law, $s=\dth\log c_\theta$, and $\ell_j$ for the derivative of $\log c_\theta$ in $u_j$ at a detection or in $a_j$ at a star, including the normalizing denominator in \eqref{dens}.

Let $\B=\bigoplus_j L^2_0(Q_j)$ with squared norm $\sum_j\norm{b_j}_{Q_j}^2$. For $b\in\B$ put $B^b_j(v)=\int_0^v b_j(r)\dd r$ and take $v_j=u_j$ at a detection and $v_j=a_j$ at a star. The nuisance operator is
\begin{equation}\label{operator}
 \A b=\sum_j\{b_j(U_j)+\ell_j(U)B^b_j(v_j)\}.
\end{equation}

\begin{lem}[Nuisance space and regularity]\label{smooth}
At fixed $\theta$ the nuisance tangent space is the closed range of $\A$, and $\norm{\A b}_P^2\ge J^{-1}\norm b_\B^2$. There is a unique $b^*$ minimizing $\norm{s-\A b}_P^2$. The efficient score $e=s-\A b^*$ has a representative with bounded continuous derivatives through order two on each closed stratum.
\end{lem}
\begin{proof}[Proof outline]
A bounded centered perturbation $1+\epsilon b_j$ of a marginal measure changes its cumulative mass by $\epsilon B^b_j$ and changes its star probability by $-\epsilon B^b_j(a_j)$. Differentiating the density and the product of marginal measures yields \eqref{operator}. Conversely, any differentiable nuisance path has marginal scores given by conditional expectation. Their integrated expansions give the same operator. Since $\E(\A b\mid U_j)=b_j(U_j)$, the conditional norm bounds give closed range and uniqueness.

In the normal equation $\E[e\A b]=0$, vary just margin $j$. After interchanging integrals, the coefficient of $b_j^*(v)$ is $-1$ because $U_j$ has unit density on its finite interval. All other terms are smooth integrals against other margins, continuous primitives or tail integrals. Solving for $b_j^*$ gives continuity. Two further substitutions give two continuous derivatives, including one-sided limits. Section~S3 develops the equation with its star term.
\end{proof}

\begin{thm}[Information under refinement]\label{refine}
The semiparametric information for $\theta$ per site is $\I=\E e^2>0$ and the efficient influence function is $e/\I$. Both $\I$ and the law of the efficient score depend on the observed margins only through the endpoint probabilities $(a_j)$. For any refining sequence of nested grids with vanishing maximum probability width, $\I_\G\uparrow\I$. More generally, for any product grid let $P_\G$ denote conditional expectation given its cells and let $\Pi_\G$ project onto $P_\G\A\B$. Then
\begin{equation}\label{loss}
 \I-\I_\G=\norm{(I-P_\G)e}_P^2+\norm{\Pi_\G P_\G e}_P^2,
 \qquad \norm{\Pi_\G P_\G e}_P=O(\Delta^2),
\end{equation}
where $\Delta$ is the maximum finite interval width on the $u$ scale. The score $e_\G=\I_\G w_\G$ converges to $e$ in $L^2(P)$ as $\Delta\to0$, even without nesting.
\end{thm}
\begin{proof}[Proof outline] Section~S4 of the Supplementary Material gives a complete proof.
The coordinates in \eqref{dens} are evaluated under the true law. To vary $\theta$ we hold $G_j$ fixed, recovering each $F_j$ by \eqref{inverse}. Strict endpoint inequalities make this a two-sided submodel. The density bounds and smoothness yield differentiability in quadratic mean by a Taylor expansion of its square root. The same argument applies to bounded marginal perturbations in Lemma~\ref{smooth}. Projection off the nuisance tangent space gives the information and efficient influence function by the semiparametric information inequality \citep{vdv}. The probability-coordinate representation contains no other features of the margins. A single anchor supplies an influence function with unit derivative in $\theta$ and zero nuisance derivatives. Therefore $\E(\psi_{\rm anchor}e)=1$ and $\I>0$.

Differentiating cell probabilities gives grouped scores $P_\G s$ and $P_\G\A b$. The latter depend only on marginal bin averages of $b_j$, since the cell probabilities use only marginal masses. All such variations are attainable. Thus
\[
 \I_\G=\inf_b\norm{P_\G(s-\A b)}_P^2,\qquad
 e_\G=(I-\Pi_\G)P_\G e .
\]
The infimum is nondecreasing under refinement and the orthogonal decomposition gives \eqref{loss}. It remains to control the second term. Represent a grouped nuisance score by $b$ constant within each marginal bin. Conditioning on the marginal bin shows $\norm b_\B\le\sqrt J\norm{P_\G\A b}_P$. Within a product cell the terms $b_j(U_j)$ are constant. The oscillation of $B_j^b$ there is at most $\Delta$ times the absolute bin value, and its supremum is bounded by $\norm{b_j}_{Q_j}$. Bounded first derivatives of $\ell_j$ and integration over cells give
\[
 \norm{(I-P_\G)\A b}_P\le C\Delta\norm b_\B .
\]
Likewise $\norm{(I-P_\G)e}_P=O(\Delta)$ by Lemma~\ref{smooth}. As $\langle e,\A b\rangle_P=0$, the inner product of the projected functions equals minus that of the two residuals. Taking the supremum over unit grouped nuisance scores proves the stated bound. The decomposition now also gives the $L^2$ convergence.
\end{proof}

\subsection{A feasible efficient estimator for exact records}
Divide the sites into two nearly equal folds, independently of their observations. On a training fold, estimate $\theta$ by the anchor and the marginal bin probabilities by their empirical frequencies. Let $\widetilde\eta$ denote the resulting pilot. Use \eqref{one} with $f$ computed on the other fold. Exchange the folds and average the two estimates weighted by the respective evaluation sample sizes. Denote this estimator by $\widehat\theta_{\rm cf}$. A vanishing adjustment for empty margins is specified below.

\begin{thm}[Attainment by growing tables]\label{cf}
Let $K=K_n\to\infty$, $K=o(\sqrt n)$, and let deterministic grids including the anchor have $K_j\asymp K$. Suppose the true probability of each finite marginal bin lies between $c/K$ and $C/K$ for fixed $0<c<C<\infty$. For grids of equal time intervals this holds when each $G_j$ has a density bounded above and away from zero on $[0,\tau_j]$. Then
\[
 \sqrt n(\widehat\theta_{\rm cf}-\theta)=
 \frac{1}{\sqrt n}\sum_{i=1}^n\frac{e(U_i)}{\I}+\op(1)
 \ \Longrightarrow\ N(0,\I^{-1}).
\]
The average of the two fitted inverse informations consistently estimates $\I^{-1}$. The abundance estimator $1/\widehat\theta_{\rm cf}$ has limiting root-$n$ variance $\lambda^4/\I$.
\end{thm}

\begin{proof}[Proof outline]
The training sample supplies marginal masses and the anchor. Include the star among the masses $m_{jr}$, and write
\[
 \delta^2=(\widetilde\theta-\theta)^2+\sum_{jr}(\widetilde m_{jr}-m_{jr})^2/m_{jr},
 \qquad \rho=\max_{jr}|\widetilde m_{jr}/m_{jr}-1|.
\]
Multinomial second moments and Bernstein's inequality give $\delta=\Op(\sqrt{K/n})$ and $\rho=\op(1)$. Write tildes for evaluation at the training pilot. With derivatives in mass coordinates, the two bounds needed on the evaluation fold are
\begin{align}
 \left\|(p-\widetilde p-D(\widetilde\eta)(\eta-\widetilde\eta))
            /\sqrt{\widetilde p}\right\|_2&=\Op(\delta^2),\label{remainder}\\
 \norm{\widetilde w-w_\G}_{L^2(p)}+
 |\I_\G(\widetilde\eta)-\I_\G(\eta)|&=\op(1).\label{stable}
\end{align}
A joint cell probability factors into a product of marginal masses and an average of the smooth density \eqref{dens}. Second derivatives of the product involve distinct visits, which allows separate second-moment bounds under the product measure. This gives \eqref{remainder} without a minimum joint cell size. Marginal conditioning bounds the nuisance score map below, so small operator perturbations yield \eqref{stable}.

Conditional on training, the identities of Theorem~\ref{group} cancel linear pilot error. The remaining bias is $\Op(K/n)=\op(n^{-1/2})$. Conditional variances control the centered error from fitted weights. Average the folds, then use the $L^2$ convergence of Theorem~\ref{refine}. The resulting influence function has the required derivative along every regular path. Section~S5 proves the uniform bounds and regularity.
\end{proof}

The result requires well-populated \emph{marginal} bins. There is no lower bound on the expected count in every joint cell. Computation can still be costly because a direct projection stores $M$ rows. The theorem covers deterministic grids or, conditionally, grids chosen on an independent pilot satisfying the mass bounds with probability tending to one. It does not justify selecting cutpoints on the same evaluation records without further analysis.

\section{Sampling and recording design}\label{sec:design}
\subsection{How much precision is lost by grouping?}
On $[0,a_j]$ define
\begin{equation}\label{W}
 W_j(u)=\int \{\partial_{u_j}e(u,u_{-j})\}^2 c_\theta(u,u_{-j})\dd Q_{-j}(u_{-j}).
\end{equation}
This includes nondetections on the other visits. Suppose the $K_j$ intervals on the probability scale have equal mass under a continuous design density $r_j$ bounded away from zero, normalized to integrate to one on $[0,a_j]$. The censoring atom always has its own category.

\begin{thm}[Information loss and optimal cutpoints]\label{knots}
As $\min_j K_j\to\infty$ with $J$ fixed,
\begin{equation}\label{leading}
 \I-\I_\G=
 \frac{1}{12}\sum_j K_j^{-2}\int_0^{a_j}\frac{W_j(u)}{r_j(u)^2}\dd u
       +o\left(\sum_j K_j^{-2}\right).
\end{equation}
Put $A_j=\int_0^{a_j}W_j(u)^{1/3}\dd u$. If $W_j>0$ everywhere, the leading loss is minimized at $r_j^*=W_j^{1/3}/A_j$. If all $W_j$ are strictly positive and the total interval budget is $K_+=\sum_j K_j$, the optimal continuous allocation is $K_j=K_+ A_j/\sum_k A_k$ and the minimum leading loss is $(\sum_j A_j)^3/(12K_+^2)$. If $W_j$ has zeros and $A_j>0$, the density result holds as an infimum by using $W_j+\epsilon$ before normalization and then letting $\epsilon\downarrow0$. A visit with $A_j=0$ contributes no term of order $K_j^{-2}$. The expansion still requires $K_j\to\infty$ for each visit, so the allocation formula does not prescribe zero bins in this case.
\end{thm}
\begin{proof}[Proof outline] Section~S6 of the Supplementary Material gives a complete proof.
By \eqref{loss} the second squared norm is $O(\Delta^4)$. On a product cell $R$ of a fixed stratum, expand $e$ around its midpoint in the finite coordinates. The density relative to a uniform distribution on those coordinates, conditional on the cell, is $1+O(\Delta)$ uniformly. Under uniform measure the linear terms are uncorrelated with variances $(\partial_j e)^2 h_{jR}^2/12$, where $h_{jR}$ is the finite width. Taylor remainders and density variation change their sum by $O(\Delta^3)$ in conditional variance, uniformly over cells. Multiplying by $P(R)$, summing and replacing midpoint derivatives by their values inside the cells gives
\[
 \norm{(I-P_\G)e}_P^2=
 \frac1{12}\sum_j\int_0^{a_j} W_j(u)h_j(u)^2\dd u+O(\Delta^3).
\]
Here $h_j(u)$ is the width at $u$. Uniform continuity and positivity give $h_j(u)=\{K_jr_j(u)\}^{-1}(1+o(1))$ uniformly. This proves \eqref{leading}. H\"older's inequality yields $(\int W_j^{1/3})^3\le\int W_j/r_j^2$, with equality at the stated density. The regularization limit follows by dominated convergence. Minimizing $\sum A_j^3/K_j^2$ under the budget by differentiation gives the allocation, with integer rounding negligible for fixed positive proportions.
\end{proof}

On the clock scale the density is $r_j^*(G_j(t))G'_j(t)$. A rapidly changing efficient score warrants shorter intervals even if detections there are relatively infrequent. The design is local because both $\theta$ and the margins are unknown before sampling. A fine pilot table can approximate the score and its derivatives, and the exact finite-grid information \eqref{project} can then compare the proposed partitions. The high-resolution formula does not assert finite-grid optimality.

\subsection{Sites, visits and duration}
Let $d_0$ denote a candidate schedule with visits, deadlines and recording grids. Assume a fixed cost per site $c(d_0)=c_s+\sum_j(c_v+c_t\tau_j+c_bK_j)>0$ and a budget $C_{\rm tot}$. For independent sites on one common schedule the local information is
\begin{equation}\label{cost}
 \left\lfloor C_{\rm tot}/c(d_0)\right\rfloor\I_{\G(d_0)}.
\end{equation}
For a finite menu, enumeration maximizes this exact criterion, or its large-budget version $\I_\G/c(d_0)$. If independent pilot estimates give consistent cell parameters on each candidate schedule and the optimum is unique, the plug-in choice is consistent by uniform convergence on the finite menu. Planning curves need to cover the longest proposed duration. The model alone cannot extrapolate past a pilot's final deadline. When travel, observation or recording costs have different forms, the denominator must reflect those costs.

Under the exact-time conditions in Section~\ref{sec:eff} there is also a first-order comparison independent of the shape of the detection curves at short exposures. Set $x_j=H_j(\tau_j)$ and let $x_j=\epsilon b_j$ with fixed $b_j>0$ and fixed $\theta$.
\begin{prop}[Weak detection]\label{rare}
For fixed $J\ge2$, as $\epsilon\downarrow0$ the binary, grouped and exact-time informations for $\theta$ all satisfy
\begin{equation}\label{rareinfo}
 \I_{\rm obs}=\frac{\sum_{j<k}x_jx_k}{1+\theta}+O(\epsilon^3).
\end{equation}
For equal small $x_j$ and individual detection probability $p$, the corresponding information for $\lambda$ is $\binom J2 p^2/\{\lambda(\lambda+1)\}+O(p^3)$.
\end{prop}
\begin{proof}[Proof outline] Section~S7 of the Supplementary Material gives a complete proof.
For an upper bound keep the margins known and use exact times. In probability coordinates $a_j=x_j+O(\epsilon^2)$. The all-star score is $O(\epsilon^2)$ by \eqref{law}. On a one-detection stratum it is $O(\epsilon)$, because at zero exposure the density factor in \eqref{dens} equals one independently of $\theta$. For exactly two detections $j,k$, the density is $1+\theta+O(\epsilon)$ and its derivative is $1+O(\epsilon)$, by differentiating \eqref{dens} at zero. All higher strata have bounded scores and total probability $O(\epsilon^3)$, since the leading density for $m$ detections is $\E[(N/\lambda)^m]>0$. Smoothness near zero makes these expansions uniform. The resulting upper bound is the right side of \eqref{rareinfo}.

For a lower bound take binary histories with unknown $x_j$. Their cell probabilities are analytic by finite differencing. A double detection in precisely $j,k$ has probability $(1+\theta)x_jx_k+O(\epsilon^3)$ with derivative $x_jx_k+O(\epsilon^3)$ in $\theta$. Singletons have probability $x_j+O(\epsilon^2)$ and $\theta$ derivative $O(\epsilon^2)$. The all-zero derivative is $O(\epsilon^2)$. A cell with $m\ge3$ detections contains the product of its $m$ corresponding $x_j$ as a factor with smooth positive leading coefficient, by integrating the density. Hence the known-margin binary information has the same leading term. The cross-information vector for $(\theta,x)$ is $O(\epsilon)$, and the nuisance block equals $\diag(1/x_j)+O(1)$ entrywise, by the singleton derivatives. Its Schur complement costs $O(\epsilon^3)$. Every admissible recording lies between these bounds. Substituting $x_j=\lambda p$ and multiplying by $\lambda^{-4}$ proves the last claim.
\end{proof}

Suppose the visits share a small-exposure planning curve $x_j=\epsilon b(\tau_j)$ on a fixed finite menu with $b$ increasing and concave, and a fixed total duration $T$. For each $J$, equal durations maximize the leading information when feasible. Indeed
\[
 \sum_{j<k} b(\tau_j)b(\tau_k)
 \le \frac{J-1}{2J}\left(\sum_j b(\tau_j)\right)^2
 \le \binom J2 b(T/J)^2 .
\]
For $b(t)=t$, zero interval cost and $c_v>0$, maximize
$(1-1/J)/(c_s+c_tT+Jc_v)$. Treating $J$ as continuous gives
\begin{equation}\label{Jstar}
 J^*=1+\sqrt{1+(c_s+c_tT)/c_v}.
\end{equation}
The derivative changes sign once. Compare the two neighboring admissible integers, respecting the bounds of the menu. This is a leading-order result for fixed candidate counts of visits. The rare-detection likelihood limits studied by \citet{boundary} concern the occurrence of infinite estimates. The information comparison alone cannot establish a Gaussian approximation in a joint limit where $n\epsilon^2$ stays bounded.

\section{What a grouped update estimates under misspecification}\label{sec:target}
A flexible timing distribution protects against errors in the shape of a detection curve. It does not protect against a different dependence law. In particular, an update that increases precision under the model may change the estimand outside it.

\begin{prop}[Target and sampling variance on a fixed grid]\label{off}
Let $q$ be a strictly positive table and let $a(q)$ collect the raw anchor and marginal log survivals. Suppose $a(q)$ is interior. Write $w=w_\G(a(q))$, $r=q-p(a(q))$ and define
\[
 T(q)=a_\theta(q)+w\tr r,\qquad
 g_q(v)=w\tr v+r\tr\dot w_{a(q)}[\dot a_q(v)]
\]
for directions $v$ of zero sum, with dots denoting directional derivatives. For independent draws from $q$, the one-step estimator in \eqref{one} using the pilot of Appendix~\ref{app} satisfies
\[
 \sqrt n\{\widehat\theta_\G-T(q)\}\ \Longrightarrow\
 N\!\left(0,\sum_c q_c\,g_q(e_c-q)^2\right),
\]
where $e_c$ denotes a cell unit vector. For $T(q)>0$ the abundance target is $1/T(q)$ and the variance on that scale is multiplied by $T(q)^{-4}$. Substitution of empirical frequencies consistently estimates the displayed variance.
\end{prop}
\begin{proof}
In a neighborhood of $a(q)$, $w=V^{-1}D(D\tr V^{-1}D)^{-1}e_1$ by the full-rank constrained minimum in Theorem~\ref{group}. Thus $w$ is smooth. The fixed-grid half-count pilot differs from $a(f)$ by $\Op(n^{-1})$, and clipping is inactive with probability tending to one. The estimator equals $T(f)+\Op(n^{-1})$ on this event. Differentiation gives
\[
 \dot T_q(v)=\dot a_{\theta,q}(v)+w\tr\{v-D\dot a_q(v)\}
                 +r\tr\dot w_{a(q)}[\dot a_q(v)].
\]
Since $w\tr D=e_1\tr$, the pilot terms outside the last summand cancel. The multinomial central limit theorem and the delta method give the result. For consistency use continuity on this neighborhood, defining the plug-in calculation arbitrarily outside it.
\end{proof}

At a model table $r=0$, so the variance reduces to $\I_\G^{-1}$. Off the model, the correction $w\tr r$ changes the target and the derivative of the weights enters its variance. This result concerns the specified pilot and a fixed grid. If a pilot reaches the constraint, a separate boundary analysis is needed.

\begin{cor}[A finite-exposure criterion for the pair target]\label{tilt}
Under Proposition~\ref{depart}(c), let $0<F_j<1$ and $s_j=-\log(1-F_j)$. Denote the mean and variance under probabilities proportional to $e^{-tN}$ times the original count probabilities by $m(t)$ and $v(t)$. Then
\[
 \lambda_{\rm pair}-\mu=
 \frac{\displaystyle\int_0^{s_1}\!\!\int_0^{s_2}
 \{m(u)m(z)-\mu v(u+z)\}\dd z\dd u}
 {\displaystyle\int_0^{s_1}\!\!\int_0^{s_2}v(u+z)\dd z\dd u}.
\]
For a nondegenerate binomial count the pair target exceeds $\mu$ at all such exposures. For a negative binomial count with positive finite size the target is strictly below $\mu$.
\end{cor}
\begin{proof}
Let $H(t)=-\log\E e^{-tN}$. Differentiation yields $H'=m$ and $H''=-v$. Integrating twice gives the denominator as $H(s_1)+H(s_2)-H(s_1+s_2)>0$. The other product integral is $H(s_1)H(s_2)$, which proves the identity.

For binomial success probability $b\in(0,1)$ write $D(t)=1-b+be^{-t}$, $c=1-b$. For negative binomial size $k$ write $b=\mu/k$, $D(t)=1+b-be^{-t}$, $c=1+b$. In both cases $m(t)=\mu e^{-t}/D(t)$ and $v(t)=\mu c e^{-t}/D(t)^2$. Hence
\[
 \frac{\mu v(u+z)}{m(u)m(z)}=\frac{cD(u)D(z)}{D(u+z)^2}.
\]
For the binomial, $D(u)D(z)\le D(u+z)$ and $c<D(u+z)$. For the negative binomial, both inequalities reverse. This proves the two signs.
\end{proof}

The corollary concerns the paired estimator within two specified families. The variance-to-mean ratio (VMR) alone does not determine the sign of the integral at a fixed exposure. In particular, a VMR diagnosis does not justify transferring either conclusion to a grouped update.

\paragraph{Two reversals.}
For equal individual deadline probabilities $p$, put $S=\varphi(1-p)$ and $S_{12}=\varphi((1-p)^2)$. Then $\lambda_{\rm pair}=\log^2(S)/\log(S_{12}/S^2)$. Consider two distributions,
\[
 A:\ \Prb(N=0)=.2,\ \Prb(N=3)=.8,\qquad
 B:\ \Prb(N=1)=.9,\ \Prb(N=6)=.1 .
\]
For $A$, the mean is 2.4 and the VMR is .6. For $B$, both are 1.5. The weak-detection limits are 4 and 1. At $p=.5$, the pair targets are respectively 1.687 and 6.415. Both signs of bias reverse. For instance, under $A$, $S=.30$ and $S_{12}=.2125$.

To evaluate the grouped target, set the individual probabilities at three cutpoints to $(.10,.25,.50)$ on both visits. Given $N=k$, the category masses are successive differences of $(1,.9^k,.75^k,.5^k,0)$. Average their outer products over $N$ to obtain $q$. Proposition~\ref{off} gives abundance targets 1.686 and 5.116. For $B$, the asymptotic standard deviation of the scaled inverse estimator is 1.554, compared with 1.694 from the working information. Neither the signs nor the magnitudes of these discrepancies are sampling artifacts.

\section{Numerical results}\label{sec:num}
\subsection{Estimator performance and calibration}
We simulated grouped histories by drawing multinomial cell counts from \eqref{law}. This is exact for the recorded intervals and avoids truncating the latent population. In the first experiment each site receives two visits of unit duration with three equal time intervals. The individual detection curves are
\begin{equation}\label{curves}
 F_1(t)=p\,\frac{1-e^{-2t}}{1-e^{-2}},\qquad F_2(t)=p\,t^{3/2},
 \qquad 0\le t\le1 .
\end{equation}
Thus the visits have equal endpoint probabilities and quite different timing. We used 3000 independent replicates per setting. The binary and three-interval estimates use \eqref{one} on all sites. The split estimate uses the same three intervals with two folds. Table~\ref{sim} reports errors on the inverse scale because inversion near zero makes abundance errors unstable. Coverage refers to a symmetric 95\% normal interval using the fitted information. No replicate was discarded.

\begin{table}[htbp]
\centering\small
\caption{Root mean squared error (RMSE) and coverage in percent for $\theta=1/\lambda$. B uses the two binary records, G the grouped table, and CF the two-fold grouped estimator. The last column gives the rejection percentage of the 5\% grouped test with eight degrees of freedom.}\label{sim}
\setlength{\tabcolsep}{5pt}
\begin{tabular}{rrr rrr rrr r}
\toprule
&&&\multicolumn{3}{c}{RMSE}&\multicolumn{3}{c}{Coverage (\%)}&\\
\cmidrule(lr){4-6}\cmidrule(lr){7-9}
$\lambda$&$p$&$n$&B&G&CF&B&G&CF&Reject\\
\midrule
1&.08&400&.8693&.8714&1.1607&92.5&94.9&91.5&1.3\\
1&.08&2000&.3750&.3749&.3958&94.1&94.5&93.6&3.2\\
1.5&.35&400&.1057&.1054&.1074&95.5&95.3&94.7&4.1\\
1.5&.35&2000&.0461&.0459&.0461&95.8&96.0&95.9&5.7\\
3&.80&400&.0277&.0275&.0278&95.5&95.1&95.1&5.1\\
3&.80&2000&.0123&.0122&.0122&95.8&95.7&96.1&5.0\\
6&.85&2000&.0165&.0132&.0162&94.6&95.0&90.2&4.4\\
6&.85&10000&.0063&.0058&.0060&95.5&95.4&94.3&5.0\\
\bottomrule
\end{tabular}
\end{table}

At $(\lambda,p,n)=(1,.08,400)$ the raw deadline formula was undefined or nonpositive in 12.0\% of replicates. Even after one update the grouped estimate was nonpositive in 9.7\%. Nominal coverage alone would conceal this problem. The chi-square approximation was conservative here. In contrast, at $(6,.85,2000)$ most sites had detections on both visits. The expected number of sites with neither detection was only $2000\exp\{-6(2p-p^2)\}=5.67$. Recording the intervals reduced RMSE by about 20\% compared with the binary estimate. Splitting this sparse sample led to undercoverage. At 10000 sites the split coverage improved to 94.3\%. The Monte Carlo standard error of a 95\% coverage estimate with 3000 replicates is about 0.40 percentage points.

To examine Theorem~\ref{cf}, we used $G_j(t)=(1-e^{-0.8\lambda})t$ on $[0,1]$, so that $F_j(1)=.8$, and $K=\lfloor n^{1/4}\rfloor$ equal time intervals, with $\lambda=3$ and $\lambda=6$. These curves correspond to $F_j(t)=-\log(1-G_j(t))/\lambda$. At $\lambda=3$ binary records already retain 98.5\% of the exact information, so the three bounds nearly coincide and this setting checks calibration only. At $\lambda=6$ binary records retain 73\%. There the scaled error fell from .588 to .557 as the grid was refined, well below the binary bound .663 and close to the exact bound .567. The Monte Carlo standard error of $\sqrt n\,$RMSE is about .01. The fitted SEs tracked the finite-grid bound and coverage was close to 95\% throughout. Three grid sizes per setting cannot establish a convergence rate.

\begin{table}[htbp]
\centering\small
\caption{Refining grids with two folds and 1500 replicates per row. The standard error (SE) column reports the mean fitted SE multiplied by $\sqrt n$. The three bounds are for binary records ($\I_{\rm B}$), the grid in use ($\I_\G$) and exact times ($\I$). The exact bound is a Richardson extrapolation from equal-mass grids with 80 and 160 intervals.}\label{grow}
\setlength{\tabcolsep}{4.5pt}
\begin{tabular}{rrr r r rrr r r}
\toprule
$\lambda$&$n$&$K$&Bias&$\sqrt n\,\mathrm{RMSE}$&$\I_{\rm B}^{-1/2}$&$\I_\G^{-1/2}$&$\I^{-1/2}$&Scaled SE&Coverage (\%)\\
\midrule
3&400&4&.00280&.572&.551&.547&.547&.552&95.1\\
3&2000&6&.00009&.537&.551&.547&.547&.547&95.7\\
3&10000&10&.00009&.539&.551&.547&.547&.547&95.5\\
6&10000&10&.00083&.588&.663&.575&.567&.575&94.8\\
6&50000&14&.00004&.582&.663&.572&.567&.572&95.1\\
6&250000&22&.00002&.557&.663&.569&.567&.569&95.3\\
\bottomrule
\end{tabular}
\end{table}

\subsection{Departures from the model}
For a smooth bivariate alternative, keep $x=H_1(s)$ and $y=H_2(t)$ from \eqref{curves} but use joint survival
\[
 S_{12}^{\rm alt}(s,t)=\{e^{\theta x}+e^{\theta y}-1\}^{-1/\theta}.
\]
This follows by averaging conditional survival with a shared gamma frailty of mean one and variance $\theta$, using conditional cumulative hazards $(e^{\theta x}-1)/\theta$ and $(e^{\theta y}-1)/\theta$ before multiplication by frailty. Here $\theta$ is a dependence index. The parameter $\lambda$ labels the generating curves only. At $(1.5,.35)$ the grouped test rejected in 4.6\% and 8.5\% of 3000 runs for $n=400$ and $2000$. At $(3,.80)$ the corresponding percentages were 7.6 and 23.9. Even at 2000 sites a substantial change in mechanism can be hard to distinguish. Both models have the same leading pair interaction at small thresholds, since $-\log S_{12}^{\rm alt}=x+y-\theta xy+O((x+y)^3)$.

A separate three-visit experiment used $\lambda=2$ and $H_j(\tau_j)=.75$. We perturbed the binary cells by the alternating sign construction of Section~\ref{sec:id} with $\epsilon=.015$ and category zero denoting detection. Each bivariate table retained its original population law. In 1500 runs at $n=400$ and 2000 the full-table test rejected 4.9\% and 5.5\% under the null and 55.0\% and 99.9\% under the perturbation. This illustrates the value of testing a higher-order restriction even when a pair identifies the parameter.

\subsection{Calibration of the simultaneous test}
We generated two-visit tables with individual detection probabilities $(.12,.27,.40)$ at three cutpoints on each visit. We used 2,000 samples per setting and 999 Gaussian multiplier draws per sample, computing the Monte Carlo tail probability with one added to both the exceedance count and the denominator. Across the five null settings, rejection at 5\% ranged from 3.95\% to 5.05\% (Section~S8). With $\lambda=6$ and $n=400$, 97 tables rejected the equalities (4.85\%). A rule using the lower cutoff $n^{-1/4}$ alone would have rejected 1,834 of the same tables (91.7\%). These are rejection rates under a true null.

At $\lambda=8$ and $n=400$, 177 of 2,000 tables lacked a required logarithm. Rejection was 4.50\% across all samples and 4.94\% among the evaluable ones. Under the gamma alternative at $\lambda=3$ and $n=2000$, rejection was only 11.4\%. These results support reporting the number of failures and caution against interpreting a small rejection rate as evidence for the assumed biological mechanism.

\subsection{Information and field effort}
\begin{figure}[htbp]
\centering
\includegraphics[width=.97\linewidth]{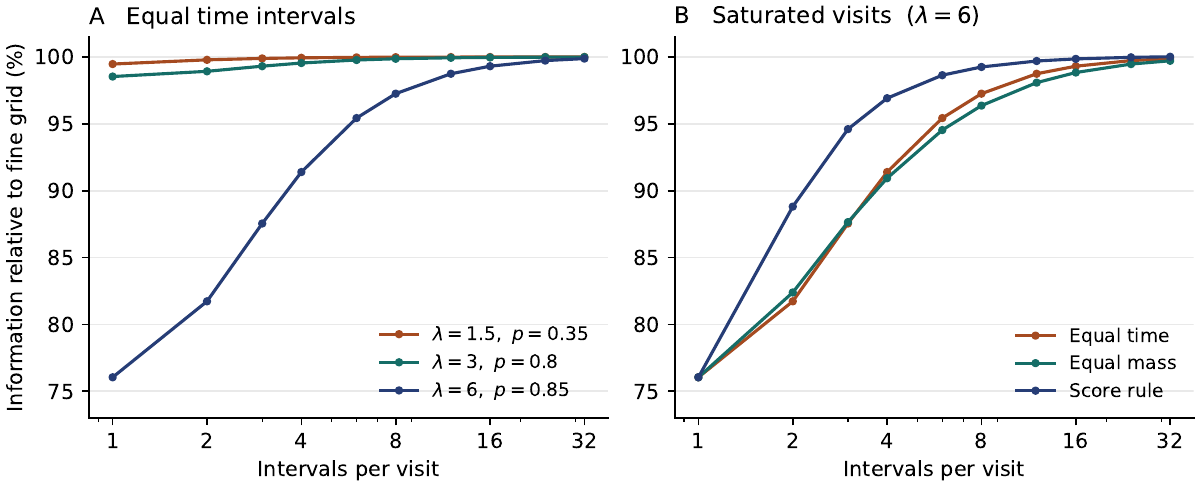}
\caption{Fraction of fine-grid information about inverse abundance retained by a coarser record. One interval corresponds to binary data. Equal mass divides the finite detection probability equally. The score rule places more boundaries where the efficient score varies rapidly.}\label{fig}
\end{figure}

We computed \eqref{project} directly under \eqref{curves}. Figure~\ref{fig} uses an 80-interval equal-probability grid as a numerical reference. The score rule approximates $W$ by finite differences of the efficient score on this reference grid, averages squared differences conditionally by row and uses the cube root as a density. Each proposed grid is then evaluated by its own grouped information. Since the grids are not all nested, a proposed grid can slightly exceed the reference.

At $(1.5,.35)$ and $(3,.80)$, the binary fractions were 99.5\% and 98.5\%. At $(6,.85)$, information rose from 2.559 for binary data to 3.075 with four equal-time intervals, 3.060 with four equal-mass intervals and 3.261 with four intervals chosen by the score rule, relative to 3.365 on the fine grid. The three interior boundaries were $(.065,.160,.319)$ and $(.271,.464,.668)$ in the two visits. The two sets differ because the individual curves differ, although their optimal probability coordinates agree by symmetry. The dependence of exact information on endpoints alone therefore does not imply that the same clock times are suitable for both visits.

Finally we enumerated $J=2,\ldots,6$ and equal visit durations $\tau=.1,.2,\ldots,4$ under the planning curve $F_j(t)=1-e^{-t}$ with two equal intervals per visit. Margins were estimated separately in the information calculation. The cost per site was $.4+J(.15+\tau)$. Table~\ref{schedule} gives the best duration at each $J$. At $\lambda=3$, the two best ratios differ by less than 0.1\%. A small change in costs could change the preferred schedule. At $\lambda=6$ the maximizer occurs at the upper limit of the menu, so the comparison gives no optimum over larger visit counts.
\begin{table}[htbp]
\centering\small
\caption{Best duration and information per unit cost, shown as $(\tau,\I_\G/c)$, among 200 schedules per planning mean. Bold entries maximize each row.}\label{schedule}
\setlength{\tabcolsep}{5pt}
\begin{tabular}{rccccc}
\toprule
$\lambda$&$J=2$&$J=3$&$J=4$&$J=5$&$J=6$\\
\midrule
1&\textbf{(1.3, .1371)}&(.8, .1336)&(.6, .1286)&(.5, .1239)&(.4, .1190)\\
3&\textbf{(1.5, .8469)}&(.9, .8462)&(.6, .8427)&(.5, .8342)&(.4, .8184)\\
6&(.6, .8022)&(.4, 1.2037)&(.3, 1.4287)&(.3, 1.5705)&\textbf{(.3, 1.6332)}\\
\bottomrule
\end{tabular}
\end{table}

\section{Field application to forest birds in Pennsylvania}\label{sec:field}
\subsection{Records and analysis choices}
We used the same Pennsylvania survey as \citet{boundary} to study unrestricted detection curves and predictive fit. Both analyses use the same records and the binary pair estimator. They do not supply independent replications. We obtained paired first detections from the Pocono Mountains study of \citet{strebel}, using their archived data and coding convention \citep{strebeldata}. The study covered four forest areas in northeastern Pennsylvania. Between 15 May and 15 June 2019, observers visited each of 385 points twice, conducting ten-minute counts within a 100-m radius and recording the first encounter in one-minute intervals. The archived table contains 385 distinct point identifiers and ten species. We used the eight species in the published case study, omitting the two additional codes BAWW and BTBW. All eight pairs of timing columns were complete. We retained every point, including points with neither visit positive.

The supplied R code uses the value 10 for nondetection. We assigned 9.9 to the last detection interval, consistent with the positive recorded counts at those entries. The individual count columns were used for a coding check and for the Poisson diagnostics in Section~\ref{sec:counts}. Among $385\times2\times8=6160$ visit-by-species records, three positive counts coincided with a nondetection time code. All three involved golden-winged warbler. The main analysis follows the time code. We also repeated that fit after removing the three affected points.

For each species we allowed separate detection distributions at the two visits and fitted a common Poisson mean across points. Our primary grouping used minutes 1--2, 3--5 and 6--10 plus nondetection on each visit. This exploratory choice separates early arrivals while pooling the sparse late intervals. We evaluated \eqref{one} on the resulting $4\times4$ table. We inverted a normal interval for $\theta$ to obtain the pointwise abundance interval. Because several tables are sparse, we also report a basic parametric bootstrap interval for $\theta$ from the 1999 tables described in Section~\ref{sec:counts}, centred at the pilot value that generated them. For comparison we calculated the binary deadline estimate directly from \eqref{raw}.

\begin{table}[htbp]
\centering\small
\caption{Paired records and estimated mean individuals per point. $D_j$ counts points detected on visit $j$ and $D_{12}$ counts points detected on both visits. B uses the binary deadline and G uses three timing intervals. Both intervals are for G. Wald inverts a normal interval for $\theta$. Bootstrap is the basic parametric bootstrap interval for $\theta$, inverted. The last column gives the bootstrap tail probability for the grouped specification test.}\label{fieldtable}
\setlength{\tabcolsep}{3.5pt}
\begin{tabular}{@{}lrrrrrccr@{}}
\toprule
&&&&&&\multicolumn{2}{c}{95\% interval}&\\
\cmidrule(lr){7-8}
Species&$D_1$&$D_2$&$D_{12}$&B&G&Wald&Bootstrap&$p_{\rm boot}$\\
\midrule
Ovenbird&365&363&351&4.350&4.287&3.398--5.806&3.231--5.580&.64\\
Red-eyed vireo&284&303&235&4.836&4.603&3.103--8.910&2.983--8.283&.52\\
Common yellowthroat&100&106&55&.776&.776&.605--1.081&.613--1.145&$>$.99\\
White-breasted nuthatch&76&53&21&.840&.840&.535--1.959&.536--2.499&.69\\
Tufted titmouse&62&54&17&.901&.886&.527--2.763&.534--3.537&.81\\
Wood thrush&25&32&9&.281&.275&.174--.661&.179--.944&.94\\
Chipping sparrow&29&34&7&.533&.516&.273--4.751&.280--$\infty$&.61\\
Golden-winged warbler&34&36&15&.249&.247&.175--.420&.178--.509&.39\\
\bottomrule
\end{tabular}
\end{table}

\subsection{What the pairing and the timing reveal}
For ovenbird, 20 points had no detection on the first visit, 22 had none on the second and eight had none on either visit. Thus the deadline estimate is
\[
 \widehat\lambda_{\rm B}
 =\frac{\log(385/20)\log(385/22)}{\log\{385(8)/(20\cdot22)\}}
 =4.350 .
\]
The grouped estimate was 4.287. Red-eyed vireo had fewer detections on each visit, yet its grouped mean was slightly higher at 4.603. The estimated individual detection probabilities at ten minutes were .690 and .668 for ovenbird and .291 and .336 for red-eyed vireo. The large overlap of the abundance intervals cautions against inferring a population ranking from these estimates.

\begin{figure}[htbp]
\centering
\includegraphics[width=.99\linewidth]{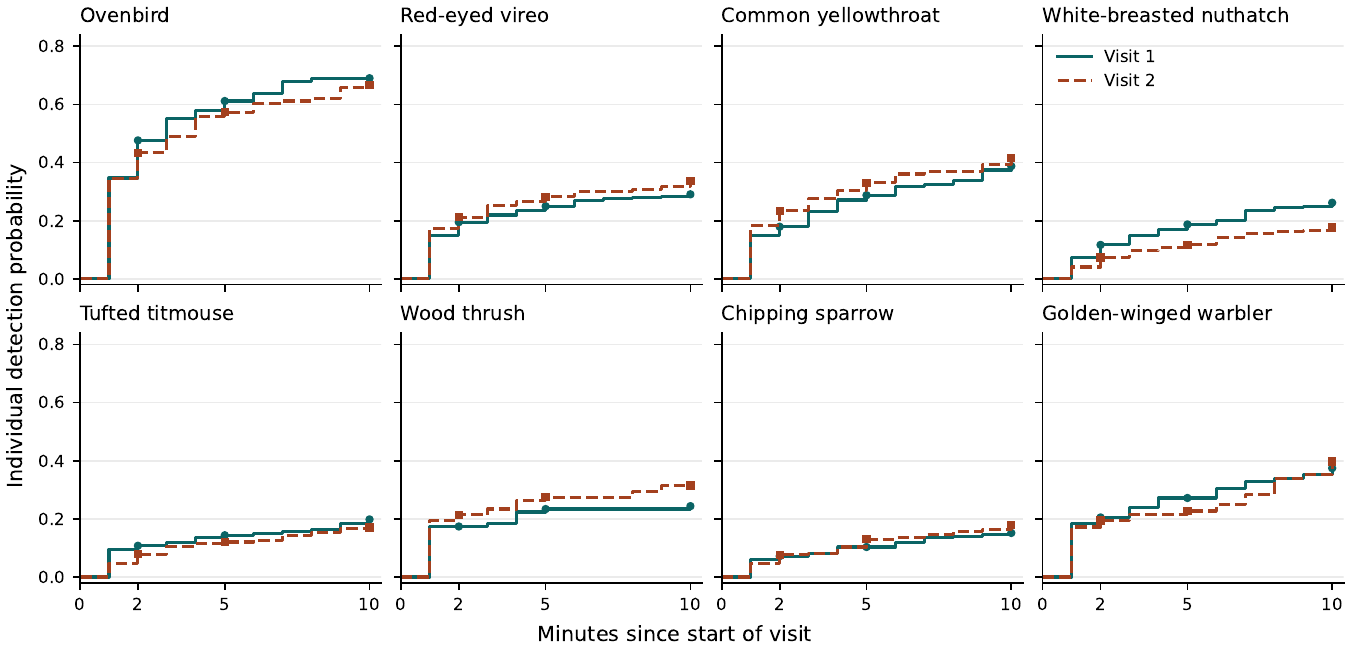}
\caption{Estimated individual detection distributions by visit. Each step is $\widehat\theta_\G[-\log\widehat S_j(t)]$ at the original minute endpoint. Markers indicate the three endpoints used to estimate the common scale. The steps reflect grouping of the observations.}\label{fieldfig}
\end{figure}

Figure~\ref{fieldfig} shows why the observed proportion of positive points is a poor proxy for individual detection. For ovenbird, 335 of 385 points had a first encounter within two minutes on visit one. The implied probability of detecting a given individual by that time was only .476. At five minutes it was .611. The same computation for visit two yielded .434 and .573. These estimates require no interpolation between minute boundaries.

\subsection{Diagnostics and sensitivity}\label{sec:counts}
Between five and twelve of the sixteen cells per species had expected counts below five under the pilot fit. We therefore supplemented the eight-degree-of-freedom reference distribution of \eqref{test} with a parametric bootstrap. For each species we drew 1999 multinomial tables of size 385 from the fitted pilot probabilities, recomputed the pilot and projection on every table and reported $(1+\#\{X^{2*}_\G\ge X^2_\G\})/2000$. None of the eight exploratory tests rejected at 5\%. The bootstrap addresses calibration under the fitted model. It cannot establish closure or rule out ecologically important departures, particularly for species with few repeat encounters.

The count columns provide a second check under an additional observation assumption. If each detected individual contributes exactly once, the within-visit count $C_j$ is a binomial thinning of $N$. Under Poisson abundance its mean equals $H_j(\tau_j)$ and its VMR is one. For ovenbird, both VMRs were below .63 (Table~\ref{counttable}). The two-sided dispersion test comparing $(n-1)\mathrm{VMR}$ with a $\chi^2_{n-1}$ reference gave $p<10^{-8}$ on both visits. Wood thrush, golden-winged warbler and common yellowthroat showed overdispersion on at least one visit. Corollary~\ref{tilt} would require a specific count family to infer a sign from these examples. The results raise concerns about the joint assumptions on counts, abundance and detection. They cannot identify the direction of bias in a grouped timing estimate (Section~\ref{sec:target}).

For a sensitivity analysis, retain closed abundance with finite variance and conditionally independent binomial counts with visit-specific probabilities common across sites. For $m_j=\E C_j>0$, write
\[
 A=\frac{\cov(C_1,C_2)}{m_1m_2},\qquad
 B_j=\frac{\var(C_j)-m_j}{m_j^2}.
\]
Total covariance and total variance give $A=\sigma^2/\mu^2$ and $B_j=(\sigma^2-\mu)/\mu^2$, so $A-(B_1+B_2)/2=1/\mu$. This adjusts the Poisson count comparison in \citet{boundary} for dispersion. Substituting sample moments with divisor $n-1$ for variances and covariance gives 3.875 individuals per point for ovenbird, compared with 4.287 from grouped timing. The inverse-scale difference (timing minus counts) is $-.0248$. Resampling 385 points with both visits and both data types together 4,000 times gave a percentile interval of $[-.0881,.0286]$ at 95\%. This contrast is compatible with zero. It provides no independent census and shares the assumptions of closure and homogeneous detectability.

\begin{table}[htbp]
\centering\small
\caption{Count diagnostics for the Poisson assumption. Under independent binomial thinning of Poisson abundance, the visit count is Poisson with mean $H_j(\tau_j)$. The columns give the mean count, $-\log$ of the proportion of points without detection, and the variance-to-mean ratio (VMR) of the counts, for visits 1 and 2.}\label{counttable}
\begin{tabular}{@{}lccc@{}}
\toprule
Species&Mean count&$-\log\widehat S_j(\tau_j)$&VMR\\
\midrule
Ovenbird&2.527, 2.455&2.958, 2.862&0.56, 0.62\\
Red-eyed vireo&1.457, 1.608&1.338, 1.547&0.95, 0.90\\
Common yellowthroat&.332, .382&.301, .322&1.15, 1.30\\
White-breasted nuthatch&.218, .148&.220, .148&0.97, 0.99\\
Tufted titmouse&.184, .158&.176, .151&1.07, 1.14\\
Wood thrush&.091, .104&.067, .087&1.71, 1.35\\
Chipping sparrow&.083, .101&.078, .092&1.11, 1.16\\
Golden-winged warbler&.112, .125&.092, .098&1.36, 1.42\\
\bottomrule
\end{tabular}
\end{table}

We also fitted two intervals split at minute 5, four split at minutes 1, 3 and 6, and all ten original intervals. For ovenbird the corresponding means were 4.286, 4.137 and 4.159. For chipping sparrow they were .526, .504 and .408. Only seven points had chipping sparrow detections on both visits. Its inverted Wald interval had a finite upper endpoint of 4.751, whereas the basic bootstrap interval had no finite upper endpoint. The conclusion about an upper limit depends on the procedure. The ten-interval estimate uses a stabilized pilot in a sparse $11\times11$ table and should be treated as a sensitivity analysis. Excluding the three discordant golden-winged warbler points changed the primary estimate from .247 to .232.

The archive lacks a forest-area indicator for stratification. The intervals assume independent, identically distributed points. The four forest areas could differ in habitat, abundance and observer conditions. The analysis pools these sources of variation, and unmodeled spatial dependence could alter uncertainty. The estimates describe mean abundance per surveyed point under the working model. The study supplies no independent census against which to measure bias.

\section{Comparison with parametric detection models}\label{sec:bench}
\subsection{Predicting paired detection histories}
Can improved fit to detection times be distinguished from improved estimation of abundance? We first ask how well each method predicts both observations at a point omitted from estimation. The baseline E is a common-rate Poisson exponential model without covariates, following the observation model and priors in the case-study code of \citet{strebeldata}. For individual detection rate $\kappa$ per minute, its joint survival is
\[
 S_{12}(s,t)=\exp\{\lambda[\exp(-\kappa(s+t))-1]\}.
\]
We used independent $N(0,1000)$ priors (variance parameterization) for $\log\lambda$ and $\log\kappa$, corresponding to JAGS precision .001. We integrated the grouped likelihood numerically after summing over $N$ analytically. This implements the intended interval model with the final detection interval distinct from censoring. We evaluated the model independently of the published MCMC draws. As a more flexible parametric competitor, W is a Poisson model with Weibull individual detection curves $F_j(t)=1-\exp\{-(\kappa_jt/10)^a\}$, a common shape $a$ and separate scales $\kappa_1,\kappa_2$, fitted by maximum likelihood. It has four parameters, against seven for the proposed method on the three-interval grid. All methods receive the same time categories in each comparison.

For each species and point $i$, we removed both visits, trained on the remaining 384 points and evaluated the probability of the omitted pair $y_i$. For the proposed method (NP) we used \eqref{one} for the inverse abundance and the stabilized marginal bin probabilities in the appendix. All training estimates in this comparison were admissible. For E we used the posterior predictive probability and for W the fitted cell probability. Define
\[
 d_i=\log p_{\rm NP}(y_i\mid y_{-i})-\log p_{\rm E}(y_i\mid y_{-i}),
 \qquad \mathcal S=\sum_{i=1}^{385}d_i ,
\]
and define $\mathcal S_{\rm W}$ in the same way with W in place of E.
We used natural logarithms. A positive difference favors NP. Omitting any point in a given cell yields the same training table, so each occupied cell requires only one refit. For E, the ratio of marginal likelihoods for the full and reduced ordered samples gives the same predictive probability. Multinomial combinatorial factors are excluded.

\begin{table}[htbp]
\centering\small
\caption{Leave-one-point-out log scores for paired detection times. The first four numeric columns use the three detection intervals of Table~\ref{fieldtable}. SE is $\sqrt{385}$ times the sample standard deviation of the paired differences. $\mathcal S_{\rm sep}$ replaces E by a maximum likelihood exponential fit with a separate rate per visit. $\mathcal S_{10}$ compares NP and E when both use all ten one-minute intervals. $\mathcal S_{\rm W}$ compares NP with the Weibull model W on three intervals. Positive values favor NP.}\label{loopt}
\setlength{\tabcolsep}{3.6pt}
\begin{tabular}{@{}lrrrrrrrr@{}}
\toprule
Species & E & NP & $\mathcal S$ & SE & $\mathcal S_{\rm sep}$ & $\mathcal S_{10}$ & $\mathcal S_{\rm W}$ & SE\\
\midrule
Ovenbird & $-463.72$ & $-419.17$ & 44.54 & 11.98 & 45.40 & 71.29 & $-2.49$ & 1.08\\
Red-eyed vireo & $-942.68$ & $-795.62$ & 147.07 & 16.69 & 146.76 & 214.90 & $-2.15$ & 1.39\\
Common yellowthroat & $-664.24$ & $-634.32$ & 29.92 & 8.40 & 30.94 & 47.16 & $-2.05$ & 1.40\\
White-breasted nuthatch & $-496.73$ & $-483.32$ & 13.40 & 6.80 & 10.63 & 7.36 & $-2.72$ & .63\\
Tufted titmouse & $-464.46$ & $-445.64$ & 18.82 & 7.10 & 19.50 & 22.54 & $-2.09$ & 1.41\\
Wood thrush & $-271.47$ & $-246.09$ & 25.38 & 7.83 & 26.32 & 41.28 & $-1.45$ & 2.22\\
Chipping sparrow & $-293.87$ & $-288.31$ & 5.56 & 4.80 & 5.30 & .61 & $-2.61$ & .91\\
Golden-winged warbler & $-301.48$ & $-291.48$ & 10.00 & 5.38 & 11.35 & 13.33 & 2.06 & 3.19\\
\bottomrule
\end{tabular}
\end{table}

All eight differences $\mathcal S$ against E were positive (Table~\ref{loopt}). Summing the eight differences within each point before computing the approximate SE gave a total of 294.70 (SE 25.70), or .0957 log units per species per point. Red-eyed vireo contributed almost half the total. At 157 points this species was detected within two minutes on both visits. When one such point was omitted, NP assigned the observed cell probability .398 and E assigned .250. This single cell contributed about 73 log units. The evidence for chipping sparrow was much weaker, particularly on the ten-interval grid. The SEs are descriptive approximations. They ignore spatial correlation and dependence induced by overlapping training sets. The analysis is exploratory, since the same study informed the grouping choice. Generalization to an independent forest remains untested.

The separate-rate comparison shows that allowing only the rate to differ between visits leaves a substantial predictive gap for several species. A further check fitting the common-rate exponential model by maximum likelihood gave a pooled three-interval gain for NP of 293.85 log units. The results implicate the shape of the detection curves. The Weibull model W, with one additional shape parameter, predicted slightly better than NP for seven species, by 1.5 to 2.7 log units on three intervals, and NP was better only for golden-winged warbler. Summed over species, NP trailed W by 13.5 log units on three intervals and by 50.6 on ten. The fitted Weibull shapes ranged from .25 to .57, so encounters were concentrated early. The Weibull abundance estimates were close to those of NP, for example 4.262 for ovenbird and 4.584 for red-eyed vireo. Thus the advantage over E reflects early concentration of encounters, which a single shape parameter captures here. The value of leaving the curves unspecified lies in robustness when no family is known to fit, at a small predictive cost. These comparisons address the prediction of observations. A higher score can result from better marginal timing curves even if the abundance estimate does not improve.

\subsection{Estimating a known mean abundance}
To assess abundance directly we generated 1000 paired data sets in each of five settings, always with 385 points, two visits and the same three detection intervals. For $0\le t\le10$ the individual curve was
\[
 F_j(t)=1-(1-p_j)^{(t/10)^a}.
\]
A common exponential law corresponds to $a=1$ and $p_1=p_2$. Values $a<1$ concentrate encounters early and $a>1$ shift them later. The unequal-rate setting keeps both curves exponential. It tests the cost of pooling the visits and cannot establish an advantage over every exponential model. In these first five settings W is correctly specified. Section~\ref{sec:stress} examines the consequences of relaxing the common-shape assumption.

\begin{table}[htbp]
\centering\small
\caption{Abundance recovery on the same simulated samples. MedAE denotes median absolute error in $\lambda$. E uses the posterior median and an equal-tail 95\% credible interval. W uses the maximum likelihood estimate and a Wald interval for $\log\lambda$. NP uses the reciprocal one-step estimate and an inverted 95\% Wald interval. Coverage is empirical. The last two columns give the percentage of samples in which NP had smaller absolute error than E and than W.}\label{recov}
\setlength{\tabcolsep}{3.4pt}
\begin{tabular}{@{}lrrcrrrrrrrr@{}}
\toprule
&&&&\multicolumn{3}{c}{MedAE}&\multicolumn{3}{c}{Coverage (\%)}&\multicolumn{2}{c}{NP wins (\%)}\\
\cmidrule(lr){5-7}\cmidrule(lr){8-10}\cmidrule(lr){11-12}
Law&$\lambda$&$a$&$(p_1,p_2)$&E&W&NP&E&W&NP&vs E&vs W\\
\midrule
Exponential &2 &1 &(.5,.5) &.147 &.140 &.146 &94.6 &95.1 &95.2 &47.0 &46.5\\
Exponential &3 &1 &(.8,.8) &.176 &.176 &.179 &93.1 &94.4 &94.9 &43.3 &45.1\\
Early &2 &.65 &(.5,.5) &.266 &.147 &.148 &59.3 &95.5 &95.2 &75.2 &50.4\\
Late &2 &1.50 &(.5,.5) &1.065 &.149 &.149 &29.5 &94.9 &95.2 &92.8 &46.2\\
Unequal rates &2 &1 &(.3,.7) &.690 &.143 &.147 &42.6 &95.0 &94.6 &90.6 &44.6\\
\bottomrule
\end{tabular}
\end{table}

Under a correct common exponential law, the median errors were similar and E more often gave the closer estimate (Table~\ref{recov}). The correctly specified W and NP had nearly equal median errors in all five settings, W gave the closer estimate in 49.6 to 55.4\% of samples, and both covered close to the nominal level. The price of leaving the curves unspecified was therefore small in these settings. Relative to E, the mean absolute error in the early-detection setting fell from .263 to .182, a paired reduction of .081 with Monte Carlo SE .007. For late detection, 24 of 1000 posterior medians under E exceeded 10 when the true mean was 2. Extreme values under the diffuse prior made mean squared errors highly unstable. We therefore emphasize medians and paired wins, and retain the replicate estimates and exponential-comparison error summaries in the numerical archive. Monte Carlo SEs for the reported percentages are at most 1.6 percentage points. These comparisons are conditional on the closed Poisson model.

\paragraph{Prior sensitivity.}
We repeated the exponential analysis on the same samples with the prior standard deviations of both log parameters reduced from $\sqrt{1000}$ to 2. In the late-detection setting the median absolute error changed from 1.065 to .902 and the number of estimates above 10 fell from 24 to 0. NP still had the smaller absolute error in 76.1\%, 90.8\% and 89.1\% of samples in the early, late and unequal-rate settings, respectively. Prior choice affects the magnitude of the extreme estimates. The advantage of NP in these three settings persisted under both priors.

\subsection{When a common Weibull shape fails}\label{sec:stress}
The four-parameter Weibull model can miss a visit difference or a feature shared by both margins. We examined these possibilities with 1,000 new paired samples per setting, $\lambda=2$, $n=385$ and the same three intervals. For $u=t/10$, the first two designs used $F_j(t)=1-2^{-u^{a_j}}$ with different $a_j$. In the third, both visits had
\[
 F_j(t)=\tfrac12 g(u)/g(1),\qquad
 g(u)=.6(1-e^{-15u})+.4(1-e^{-.5u}).
\]
All three designs keep the individual deadline probability at .5 and the same binary law. The mixture describes each waiting-time distribution independently across visits. It does not give individuals a persistent random effect.

\begin{table}[htbp]
\centering\small
\caption{Common-shape misspecification. Median absolute errors refer to abundance. Coverage and its paired difference (NP minus W) are in percentage points. MCSE is the Monte Carlo standard error of the difference. The last column gives the percentage of paired samples with smaller absolute error for NP.}\label{stress}
\setlength{\tabcolsep}{5pt}
\begin{tabular}{@{}lrrrrrrr@{}}
\toprule
&\multicolumn{2}{c}{MedAE}&\multicolumn{2}{c}{Coverage (\%)}&&&\\
\cmidrule(lr){2-3}\cmidrule(lr){4-5}
Timing law & NP & W & NP & W & Difference & MCSE & NP wins\\
\midrule
Shapes $(.8,1.2)$ & .1564 & .1543 & 94.9 & 94.7 & 0.2 & 0.55 & 50.2\\
Shapes $(.5,2)$ & .1445 & .1603 & 95.7 & 92.2 & 3.5 & 0.88 & 56.8\\
Shared mixture & .1459 & .1450 & 95.7 & 96.9 & $-1.2$ & 0.49 & 47.7\\
\bottomrule
\end{tabular}
\end{table}

The largest difference arose when early encounters on one visit were paired with delayed encounters on the other (Table~\ref{stress}). The NP interval covered 3.5 percentage points more often than the fitted Weibull interval. With a common mixture, the two median errors were almost identical. Flexible margins therefore had their clearest benefit in the strongly asymmetric design. The comparison includes the interval procedures as well as the estimators. W uses a model-based Hessian even under misspecification. Section~S8 gives optimization checks.

\section{Discussion}
For a team deciding what to record, the first calculation is the expected number of paired encounters and paired nondetections. If paired encounters are rare, Proposition~\ref{rare} explains why finer timing has a limited first-order return for estimating abundance. Extra cutpoints still permit testing restrictions that two binary records cannot check. At the opposite extreme, early cutpoints can recover differences between sites that nearly always yield a detection. In our saturated example four score-based intervals recover most of the fine-grid information.

The connection between the grouped and exact experiments makes these recommendations calculable. A pilot study can estimate the endpoint probabilities and the conditional variation of the efficient score. Theorem~\ref{knots} then supplies candidate intervals. For a small recording budget the final comparison should use the finite-grid information, with realistic time costs and sensitivity to alternative pilot values. Theorem~\ref{cf} assumes a deterministic or independent grid and fixed visit count. Selecting intervals on the same records used for estimation remains an open problem, as does scalable estimation with many visits.

The numerical evidence also separates prediction from abundance recovery. A common-shape Weibull model predicted the paired bird records slightly better for seven species, and it estimated abundance accurately in many of our simulations. The unrestricted estimator provides a useful sensitivity analysis when observers or visits might have different timing profiles. Neither predictive agreement nor an acceptable residual test establishes population closure. In particular, shared observability and turnover can alter abundance while preserving the entire two-visit law.

The distinction between an estimator's target and its precision matters most when abundance is the scientific endpoint. Under the working law, efficient weighting combines redundant information about one parameter. Under a different law, the same weights can change what is estimated. Reporting both the paired and the grouped estimates, along with model checks and any independent count information, makes this sensitivity visible. The ovenbird comparison illustrates why the direction of bias remains uncertain without stronger information about the count process.

\section*{Supplementary material}
Sections S2--S7 give detailed proofs for the efficiency and design results. Section S8 reports calibration and fitting diagnostics. The accompanying archive includes the scripts, input data, numerical output and checks of the derivatives and projections.

\section*{Data and reproducibility}
The original Pennsylvania case-study file is distributed under CC BY 4.0 \citep{strebeldata}. All field analyses use the archived observations. No new fieldwork was conducted. The numerical archive provides seeds, simulation summaries, paired comparator draws and instructions for rebuilding both documents.

\section*{Declaration of generative AI use}
The author used a generative AI tool (Claude, Anthropic) only for proofreading the manuscript
text and for revising the analysis code. All theoretical results, analyses and conclusions are
the authors’ own; the authors checked all AI-assisted changes and take full responsibility for
the content of this article.
\appendix
\section{Implementation details}\label{app}
For a grid corner write $z=\prod_j(1-\theta h_j)$ and $z_{-j}=\prod_{k\ne j}(1-\theta h_k)$, setting $h_j=0$ for omitted coordinates. For $S=\exp((z-1)/\theta)$ the derivatives used before differencing are
\[
 \dth S=S\frac{1-z-\theta\sum_j h_j z_{-j}}{\theta^2},\qquad
 \partial_{h_j}S=-S z_{-j}.
\]
A derivative with respect to a particular cutpoint is zero at corners not using that cutpoint. Applying the cell difference operator to these derivatives yields $D$. Factor the standardized nuisance columns using a thin QR decomposition. The inverse-abundance update uses $z$ from \eqref{project}, and the test projects the standardized residual first off $Q$ and then off this remaining vector. This procedure avoids inverting an $M$-dimensional covariance matrix.

For the numerical experiments, with $m$ training sites, add $1/2$ to each marginal category count and normalize within visit. For the anchor on the first two deadlines use these marginal hazards and joint survival $(n_{12}+1/2)/(m+1)$. Clip the pilot inverse abundance to $[\epsilon_m b,(1-\epsilon_m)b]$, where $b=1/\max_j\widetilde H_j(\tau_j)$ and $\epsilon_m=\min(10^{-5},1/m)$. This makes every pilot cell positive and is asymptotically inactive in the interior. The reported one-step estimates are unconstrained. The raw failure column in the numerical files is computed before stabilization.

For the score-based partitions, the reference grid uses $80$ finite bins per visit, each of mass $a_j/80$. Multiply its influence vector by the information to recover the efficient score. Differentiate down the finite rows using centered differences with second-order one-sided differences at the ends. Conditional second moments use the joint probabilities of all columns, including the star. Add $10^{-8}\max W_j$ to the resulting row values, take cube roots and normalize. Inverting the piecewise linear cumulative design function yields the cutpoints. The two probability scales are symmetric in the example, so the same calculation applies to both visits.

\section{Numerical integration for the exponential comparison}
We used coordinates $u=\log(10\lambda\kappa)$ and $v=\log(10\kappa)$ with unit absolute Jacobian relative to $(\log\lambda,\log\kappa)$. At a corner $(s,t)$ the log survival is $e^{u-v}\operatorname{expm1}[-e^v(s+t)/10]$. Double differences give the cell probabilities. We used a midpoint grid over $[-8,6]$ in $u$ and $[-8,5]$ in $v$, supplemented by 96 Gauss--Legendre nodes in $v$ over $[-200,-8]$ to accommodate large abundance and small rate. For prediction, changing the central spacing from .05 to .025 changed every occupied-cell log prediction by less than $2\times10^{-8}$. We used the finer result. 

For the abundance simulations we integrated directly in $(u,z)$, where $z=\log\lambda$ and $v=u-z$. This parameterization allows the marginal posterior distribution of $z$ to be integrated on its own grid. We used midpoint integration in $u$ over $[-8,6]$ with step .025 and cumulative Simpson integration in $z$ over $[-8,14]$ and $[14,210]$ with steps .025 and .125. We inverted the resulting cumulative probabilities by local cubic interpolation and exponentiated the quantiles. We repeated the calculation with all three steps doubled for every sample. The largest absolute difference between log posterior medians was 0.00052. Coverage indicators differed in 2 of 5000 samples. The comparison assesses discretization within these numerical integration limits. It does not bound the error in arbitrary tail functionals. Log likelihood calculations use a cell probability floor of $10^{-290}$ to avoid numerical logarithms of zero. The sensitivity fits by maximum likelihood used bounded log parameters and local optimization.

\clearpage
\bibliographystyle{plainnat}
\bibliography{reference}
\end{document}